\documentclass[a4paper,fleqn]{cas-sc}

\usepackage[numbers,sort&compress]{natbib}
\usepackage{amsfonts,amsmath,amssymb,amsthm}
\usepackage{algorithm}
\usepackage{algpseudocode}
\usepackage{booktabs}
\usepackage{multicol,multirow}
\usepackage{comment}
\usepackage{placeins}
\usepackage{makecell}
\usepackage{adjustbox}\usepackage{float}
\hypersetup{hypertexnames=false}

\def\tsc#1{\csdef{#1}{\textsc{\lowercase{#1}}\xspace}}
\tsc{WGM}
\tsc{QE}

\newtheorem{proposition}{Proposition}
\newdefinition{rmk}{Remark}

\begin{document}
\let\WriteBookmarks\relax
\renewcommand\floatpagefraction{.75}
\renewcommand\textfraction{.1}

\shorttitle{Random-feature Flux Reduction for Two-phase Flow}    

\shortauthors{P. Li, J. Chen and H. Zhang}  

\title [mode = title]{Conservative Piecewise Random-Feature Flux Reduction for Two-Phase Flow in Porous Media}

\author[1,2]{Peiqi Li}[orcid=0009-0005-9789-0509]
\ead{Peiqi.Li23@student.xjtlu.edu.cn}
\credit{Conceptualization, Methodology, Visualization, Writing--Original draft}
\affiliation[1]{organization={Department of Applied Mathematics, Xi'an Jiaotong-Liverpool University},
            city={Suzhou},
            postcode={215123}, 
            country={China}}
\affiliation[2]{organization={Department of Mathematical Sciences, University of Liverpool},
            city={Liverpool},
            postcode={L69 3BX}, 
            country={UK}}

\author[1]{Jie Chen}[orcid=0000-0003-1036-007X]
\cormark[1]
\ead{Jie.Chen01@xjtlu.edu.cn}
\credit{Methodology, Supervision, Writing--Reviewing \& Editing}

\author[1]{Hui Zhang}[orcid=0000-0001-7245-0674]
\ead{Hui.Zhang@xjtlu.edu.cn}\credit{Methodology, Supervision, Validation, Writing-Review \& editing}

\cortext[1]{Corresponding author}
\begin{abstract}
Repeated pressure--flux solves account for a substantial computational cost in implicit pressure--explicit saturation (IMPES) simulations of two-phase flow in porous media. In this paper, we propose a conservative piecewise random-feature flux-reduction method for this flow calculation. Fixed random features generate face-flux candidates, and null-space projection and singular value decomposition (SVD) construct a compressed divergence-free basis. A source-compatible lifting completes an affine flux space satisfying the discrete total-volume balance. A saturation-dependent variational problem determines the reduced coefficients, and a projected residual triggers their refresh or reuse. An energy identity relates the coefficient residual to the flux difference from the current reduced minimizer. Saturation is advanced on the finite-volume grid using SSP-RK2. Experiments with homogeneous permeability comprise a smooth manufactured solution, Buckley--Leverett displacement, and a quarter five-spot problem. For the quarter five-spot problem, the maximum saturation relative $L^1$ errors are $1.19\times10^{-3}$ and $1.56\times10^{-3}$ over saved outputs. Complete wall-time speedups are 5.66 and 18.36 on the $64^2$ and $128^2$ grids, respectively.
\end{abstract}



\maketitle

\section{Introduction}

Two-phase flow simulation supports reservoir development, groundwater remediation, carbon dioxide storage, and underground energy storage \cite{benson2008co2,heinemann2021enabling,mercer1990review,rostron2018multiphase}. 
Pressure and total mobility determine phase velocities, and saturation changes feed back through the relative permeabilities \cite{chen2006computational,miller1998multiphase}. 
The coupled equations describe sharp displacement fronts \cite{buckley1942mechanism}, whose numerical approximation requires locally conservative fluxes \cite{eymard2000finite,jenny2003multi}. Repeated flow--transport solves on fine grids create substantial computational costs \cite{chen2006computational,jenny2003multi}.

Two-phase flow equations can be advanced with fully implicit, sequential implicit, and implicit pressure-explicit saturation (IMPES) schemes \cite{chen2006computational,chen2019fully,chen2021new,coats2000note,jiang2019nonlinear,moncorge2018sequential}. 
The fully implicit method solves coupled nonlinear pressure--saturation systems at each time step \cite{chen2019fully,monteagudo2007comparison}. 
The sequential implicit method decouples the pressure and transport subproblems and handles their coupling via outer iterations \cite{moncorge2018sequential,jiang2019nonlinear}. 
The IMPES method computes pressure and total flux for a fixed saturation field and then updates saturation explicitly \cite{chen2006computational,coats2000note,chen2019fully,chen2021new}. Algorithm~\ref{alg:impes_reference} summarizes the reference IMPES procedure. 
As the saturation field evolves, the saturation-dependent total mobility and face transmissibilities change, requiring the pressure–flux subsystem to be repeatedly reassembled and solved \cite{chen2004improved}. 
For fine-grid simulations over many time steps, this repeated elliptic solve can become a dominant computational cost \cite{redondo2018efficiency}.

In recent years, neural networks have provided a new computational approach for solving partial differential equations (PDEs). 
Physics-informed neural networks (PINNs) train continuous solution representations by minimizing the residuals of governing equations and initial-boundary conditions, while neural operator methods such as deep operator network (DeepONet) and Fourier neural operator (FNO) learn the operator mapping between input functions and solutions \cite{li2020fourier,lu2021learning,raissi2019physics}. 
For two-phase flow problems, data-driven and physics-constraint models have been applied to predict pressure and saturation fields, and their temporal evolution based on permeability fields, reservoir parameters, and well control conditions, as well as for history matching, uncertainty quantification and parametric studies requiring numerous forward problem evaluations \cite{aslam2026hybrid,jiang2024fourier,jin2020deep,lin2025layer,mo2019deep,tang2020deep,wang2020efficient,wen2022u,zhang2026pi,zhong2019predicting}. 
Such methods generally take full numerical solutions or global state variables as learning targets to construct surrogates for the original PDE solvers. 
Residual-based adaptive training has also been studied for two-phase flow \cite{hanna2022residual}.

\begin{algorithm}[H]
\caption{Reference finite-volume IMPES procedure}
\begin{algorithmic}[1]
\Require FV mesh, initial saturation $\boldsymbol S^0$, fluid parameters, source and boundary data, final time $T$
\State Set $t\gets0$ and initialize $\boldsymbol S\gets\boldsymbol S^0$
\While{$t<T$}
    \State Select a stable time step $\Delta t$ from the CFL condition
    \For{each transport stage or substep required by the chosen explicit integrator}
        \State Evaluate phase mobilities and transmissibilities from the stage saturation
        \State Assemble and solve the full-order pressure system
        \State Reconstruct the total face flux $\boldsymbol u$
        \State Evaluate the water-face flux and the stage transport residual
    \EndFor
    \State Complete the explicit saturation update
    \State Set $t\gets t+\Delta t$
\EndWhile
\State Return pressure, total flux, and saturation at requested output times
\end{algorithmic}
\label{alg:impes_reference}
\end{algorithm}

Hybrid approaches embed learned components in numerical solvers. 
For instance, learning-based methods have been adopted to construct preconditioners and coarse spaces or transfer operators for multigrid methods \cite{greenfeld2019learning,li2026applying,liu2026approximating,luz2020learning}, supply initial guesses for nonlinear iterations and Krylov solvers \cite{eshaghi2026nows,huang2020int}, approximate unresolved closure relations \cite{iskhakov2021integration}, and replace linear or elliptic subproblems such as pressure projection \cite{bai2026hybrid,tompson2017accelerating}. 
For porous media flow simulations, such approaches include several strategies. Neural networks generate multiscale basis functions or perform flow upscaling \cite{chan2020data,lin2026deep,wang2023machine,wang2025deep}. 
They dynamically control nonlinear iterations in multiphase flows \cite{silva2021machine}. 
Physics-constrained pressure or predictive solvers can be embedded into time marching for two-phase flows \cite{kong2026picnn,lv2026accelerating,zhang2023physics}. 
The learned components target specific stages of the numerical solution procedure \cite{silva2021machine,kong2026picnn,eshaghi2026nows}. 
In pressure--transport splitting, saturation updates use the total face fluxes. 
Reduced fluxes must satisfy the discrete divergence constraint with the prescribed sources \cite{carlberg2018conservative,kong2026picnn}.

In this paper, we propose a conservative piecewise random-feature flux-reduction method for IMPES simulations of two-phase flow. 
Piecewise nonlinear activation (such as \texttt{tanh}) with fixed randomly generated input-to-hidden coefficients generate flux candidates through transmissibility mappings and direct face evaluation. 
Conservative projection and compression produce a divergence-free basis, which combines with a source-compatible lifting to define the flux space. 
A saturation-dependent variational problem determines the reduced coefficients. During time integration, a projected residual and a reuse limit determine when these coefficients are recomputed. 
The resulting total face fluxes drive the finite-volume saturation update.

The main contributions are as follows:
\begin{enumerate}
    \item We construct a conservative affine face-flux space from fixed piecewise random features, mesh operators, and reference coefficients. The lifting carries the prescribed sources, and the compressed basis supplies divergence-free flux corrections.
    \item We formulate the reduced flow solve and its residual-triggered coefficient refresh and reuse. An energy identity connects the coefficient residual to the flux difference from the current variational minimizer.
\end{enumerate}

The smooth manufactured problem tests the discrete flow--transport implementation with time-dependent forcing. Buckley--Leverett displacement examines the advancing front against the entropy solution. The quarter five-spot experiment evaluates two-dimensional flow approximation, production responses, and computational cost, including refresh and random-feature comparisons.

The remainder of this paper is organized as follows. Section 2 presents the incompressible two-phase flow model and its finite-volume discretization. Section 3 develops the conservative piecewise random-feature flux space, the reduced variational problem, and the adaptive online solution procedure. Section 4 reports the three numerical experiments and their results. Section 5 analyzes the conservative space and the computational effects of coefficient reuse. Section 6 concludes the paper.

\section{Mathematical model and finite-volume formulation}\label{sec:mathematical_foundation}

We consider the bounded porous medium $\Omega\subset\mathbb{R}^2$, which is occupied by incompressible and immiscible water-oil flow. Capillary pressure and gravity are neglected, so both phases share a common pressure and their saturations are complementary,
\begin{equation}
    p_w=p_o=p,\quad S_w+S_o=1. \notag
\end{equation}
The mobility of phase $\alpha$ is defined by $\lambda_\alpha=\frac{k_{r\alpha}}{\mu_\alpha}$. The total mobility and the water fractional flow function are
\begin{equation}
    \lambda_t=\lambda_w+\lambda_o, \quad f_w(S_w)=\frac{\lambda_w(S_w)}{\lambda_t(S_w)}. \notag
\end{equation}
The phase velocities follow Darcy's law:
\begin{equation}
    \mathbf{u}_{w/o}=-\lambda_{w/o}(S_w)\boldsymbol{K}\nabla p
\end{equation}
where $\boldsymbol{K}$ is the absolute permeability tensor. Summing up the phase conservation equations, one obtains an elliptic flow problem coupled to a nonlinear saturation equation:
\begin{equation}
    \begin{aligned}
        \phi\frac{\partial S_w}{\partial t}+\nabla\cdot\left[ f_w(S_w)\mathbf{u}_t\right] &= q_w, \\
        \nabla\cdot\mathbf{u}_t&=q_t,\\
        \mathbf{u}_t&=-\lambda_t(S_w)\boldsymbol{K}\nabla p,
    \end{aligned}
\end{equation}
where $\phi$ is the porosity, $\mathbf{u}_t=\mathbf{u}_w+\mathbf{u}_o$ and $q_t=q_w+q_o$. The initial and boundary conditions are prescribed as
\begin{equation}
    S_w(\boldsymbol{x},0)=S_w^0,\quad p_D~\operatorname{on}~\Gamma_D,\quad \mathbf{u}_t\cdot\mathbf{n}=g_N~\operatorname{on}~\Gamma_N. \notag
\end{equation}

An injection saturation is additionally specified wherever the total velocity enters the domain. The source terms may represent distributed forcing or wells. Their particular definitions, together with the associated phase splitting will be given in the numerical experiments.

We use a cell-centered finite-volume discretization on a Cartesian mesh. Pressure and saturation are stored at cell centers, while the total volumetric flux is associated with mesh faces. Let $\boldsymbol{p}$, $\boldsymbol{S}$ and $\boldsymbol{u}$ collect the discrete pressure, water saturation and integrated face fluxes. The signed cell–face incidence matrix $B$ represents the discrete divergence. The diagonal matrix $T(\boldsymbol{S})$ contains the two-point transmissibilities evaluated with the current total mobility. Prescribed pressure data are collected in $\boldsymbol{d}$, while volumetric sources and prescribed Neumann fluxes are incorporated into $\boldsymbol{b}$.

The discrete flow problem therefore takes the compact form
\begin{equation}
    \boldsymbol{u}=T(\boldsymbol{S})(B^\top\boldsymbol{p}-\boldsymbol{d}),~B\boldsymbol{u}=\boldsymbol{b}.
\end{equation}
Eliminating the face flux produces the full-order pressure system
\begin{equation}
    BT(\boldsymbol{S})B^\top\boldsymbol{p}=\boldsymbol{b}+BT(\boldsymbol{S})\boldsymbol{d}.
\end{equation}
For a pure Neumann problem, the source vector must belong to the range of $B$. A zero-mean pressure constraint or a prescribed reference pressure is then used to remove the constant null mode.

Saturation transport remains on the full FV grid. With the pore-volume matrix
\begin{equation}
    M_\phi=\operatorname{diag}(\phi_E|E|), \notag
\end{equation}
where $E$ is the control volume, the semi-discrete water balance is
\begin{equation}
    M_\phi\frac{d\boldsymbol{S}}{dt}+B\boldsymbol{F}_w(\boldsymbol{S},\boldsymbol{u})=\boldsymbol{b}_w,\quad [\boldsymbol{F}_w]_f=f_w\left(S_f^{\operatorname{up}}\right)u_f.
\end{equation}

The upwind saturation is selected according to the direction of the total face flux. A single numerical flux is assigned to each internal face and enters the adjacent cells with opposite signs. This construction preserves the cellwise water balance. The oil flux follows from $\boldsymbol{F}_o=\boldsymbol{u}-\boldsymbol{F}_w$. Consequently, a consistent source decomposition $\boldsymbol{b}=\boldsymbol{b}_w+\boldsymbol{b}_o$ also yields the corresponding cellwise oil balance.

Flow and transport are coupled through an IMPES-type sequential procedure \cite{chen2019fully,chen2021new}. At each Runge-Kutta stage, the saturation is fixed while the total mobility and transmissibilities are updated. The pressure problem is solved implicitly, the total flux is reconstructed, and the saturation is advanced explicitly using the resulting face fluxes. In the present implementation, the transport update is performed with the two-stage strong stability-preserving Runge-Kutta scheme (SSP-RK2):
\begin{equation}
    \begin{aligned}
        \boldsymbol{S}^{(1)}&=\boldsymbol{S}^n+\Delta t\mathcal{L}(\boldsymbol{S}^n,\boldsymbol{u}^n),\\
        \boldsymbol{S}^{n+1}&=\frac{1}{2}\boldsymbol{S}^n+\frac{1}{2}\left[ \boldsymbol{S}^{(1)}+\Delta t\mathcal{L}\left( \boldsymbol{S}^{(1)}, \boldsymbol{u}^{(1)} \right) \right].
    \end{aligned}
\end{equation}
Here $\mathcal{L}$ denotes the finite-volume transport operator. The stage fluxes are defined by $\boldsymbol{u}^n=\boldsymbol{u}(\boldsymbol{S}^n)$ and $\boldsymbol{u}^{(1)}=\boldsymbol{u}(\boldsymbol{S}^{(1)})$, where each total face flux is reconstructed from the pressure solve using the corresponding stage saturation. The second-stage flux is evaluated using the stage saturation. The time step satisfies a suitable CFL restriction. The numerical experiments specify the upwind or MUSCL reconstruction, the time-step bounds, and the saturation-bound treatment used in each case.

This discretization defines the full-order reference model.

\section{Conservative piecewise random-feature flux reduction}\label{sec:random_feature_flux_reduction}
The method computes pressure--flux updates in a conservative affine space and advances cellwise saturation with finite volumes. Fixed random features generate the flux candidates offline. During time integration, a saturation-dependent energy minimization determines the reduced coefficients, and a projected residual controls their reuse.

\subsection{Conservative random-feature basis construction}
The random-feature construction follows the fixed-feature approach \cite{rahimi2007random,chen2022bridging,chen2023randomtime,chi2024random,shang2023randomized,sun2024local}. Let $\{\Omega_\ell\}_{\ell=1}^{N_p}$ be a non-overlapping partition of $\Omega$. A pressure candidate on patch $\ell$ is
\begin{equation}
 \phi_{\ell j}(\boldsymbol x)=\chi_\ell(\boldsymbol x)
 \tanh\!\left(\boldsymbol\omega_{\ell j}^{\top}\widehat{\boldsymbol x}+\beta_{\ell j}\right),
 \qquad j=1,\ldots,m_\ell,
\end{equation}
where $\chi_\ell$ is the patch indicator. The coordinates are normalized within each patch for the manufactured and Buckley--Leverett problems, and over the domain for the quarter five-spot problem. The sampled weights and biases remain fixed throughout each simulation. Their cellwise values form the matrix $\Phi$.

Let $B$ act on the free face-flux degrees of freedom. Prescribed no-flow faces are excluded from this space and assigned zero flux. The manufactured and Buckley--Leverett candidates are obtained from
\begin{equation}
 C=T^{\mathrm{ref}}B^\top\Phi,
\end{equation}
where $T^{\mathrm{ref}}$ uses the initial saturation. The quarter five-spot candidates also contain face features,
\begin{equation}
 C=T^{\mathrm{geom}}B^\top\Phi+\alpha F,\qquad \alpha=0.25.
 \label{eq:face_candidates}
\end{equation}
Here $T^{\mathrm{geom}}$ contains permeability and face geometry. Interior faces are oriented along the positive coordinate directions and assigned to the patch containing their center. The direct face features are
\begin{equation}
 F_{f,(\ell j)}=\chi_\ell(\boldsymbol x_f)
 \tanh\!\left(\boldsymbol\omega_{\ell j}^{\top}\widehat{\boldsymbol x}_f+\beta_{\ell j}\right),
 \label{eq:direct_face_features}
\end{equation}
using the same sampled weights and biases as the corresponding cell feature.

Each candidate is projected onto the kernel of $B$ using the Euclidean projection
\begin{equation}
 \mathcal P_0\boldsymbol c=\mathop{\arg\min}_{B\boldsymbol v=0}
 \frac12\|\boldsymbol v-\boldsymbol c\|_2^2
 =\boldsymbol c-B^\top(BB^\top)^\dagger B\boldsymbol c.
 \label{eq:conservative_projection}
\end{equation}
The inverse is evaluated using a fixed sparse factorization. For a pure Neumann problem, an augmented system imposes zero volume-weighted mean on the potential.

For the homogeneous square-grid quarter five-spot problem, $T^{\mathrm{geom}}=\kappa I$ for a constant $\kappa>0$. The projection satisfies
\begin{equation}
 \mathcal P_0B^\top=0,\qquad
 \mathcal P_0C=\alpha\mathcal P_0F.
 \label{eq:qfs_effective_candidates}
\end{equation}
The conservative flux space for this problem is therefore generated by the projected face features.

Singular value decomposition compresses the projected candidates,
\begin{equation}
 \mathcal P_0 C=U\Sigma V^\top,\qquad
 \Psi=U_{[:,1:r]},\qquad B\Psi=0.
\end{equation}
Singular values above $10^{-10}$ times the largest singular value are retained, subject to the prescribed rank cap. The manufactured-solution basis is projected again after compression. The quarter five-spot basis undergoes two additional projection and thin-QR steps.

For the Buckley--Leverett problem, let $\boldsymbol g$ have vertical-face fluxes equal to the face areas, with signs following the boundary orientation, and zero horizontal-face fluxes. The normalized horizontal throughflow mode $\boldsymbol e=\boldsymbol g/\|\boldsymbol g\|_2$ satisfies $B\boldsymbol e=0$. This mode is explicitly retained. The projected candidates are orthogonalized against $\boldsymbol e$ before compression, giving
\begin{equation}
 (I-\boldsymbol e\boldsymbol e^\top)\mathcal P_0 C=U\Sigma V^\top,
 \qquad \Psi=[\boldsymbol e,\ U_{[:,1:r-1]}].
\end{equation}
Conservative projection and SVD map the patchwise candidates to the final face-flux basis.

\subsection{Reduced variational formulation}
A source-compatible lifting is defined by
\begin{equation}
 \boldsymbol u_{\mathrm{lift}}=B^\top(BB^\top)^\dagger\boldsymbol b,
 \qquad B\boldsymbol u_{\mathrm{lift}}=\boldsymbol b.
\end{equation}
The reduced flux belongs to the affine space
\begin{equation}
 \boldsymbol u_r=\boldsymbol u_{\mathrm{lift}}+\Psi\boldsymbol a,
 \qquad B\boldsymbol u_r=\boldsymbol b.
 \label{eq:affine_conservation}
\end{equation}
Thus every coefficient vector satisfies the discrete total-volume balance. For the manufactured problem, the lifting is updated at every flow evaluation using the current source $\boldsymbol b(t)$. The Buckley--Leverett lifting is zero. The fixed well rates in the quarter five-spot problem give a time-independent lifting, computed offline.

With $W(\boldsymbol S)=\operatorname{diag}(T_f(\boldsymbol S)^{-1})$ on the free faces, the coefficients minimize
\begin{equation}
 \boldsymbol a^*=\mathop{\arg\min}_{\boldsymbol a\in\mathbb R^r}
 \left\{\frac12\left\|W^{1/2}(\boldsymbol u_{\mathrm{lift}}+\Psi\boldsymbol a)
       +W^{-1/2}\boldsymbol d\right\|_2^2
       +\frac\gamma2\|\boldsymbol a\|_2^2\right\}.
 \label{eq:energy_minimization}
\end{equation}
The boundary vector $\boldsymbol d$ follows the sign convention in the discrete Darcy equation. Equivalently, let
\begin{equation}
 A_r=W^{1/2}\Psi,\qquad
 \boldsymbol y_r=-W^{1/2}\boldsymbol u_{\mathrm{lift}}-W^{-1/2}\boldsymbol d.
\end{equation}
Then the objective is $\tfrac12\|A_r\boldsymbol a-\boldsymbol y_r\|_2^2+\tfrac\gamma2\|\boldsymbol a\|_2^2$. The implementation assembles the Gram matrix and right-hand side directly,
\begin{equation}
 G_r=\Psi^\top W\Psi,\qquad
 \boldsymbol f_r=-\Psi^\top(W\boldsymbol u_{\mathrm{lift}}+\boldsymbol d),
 \qquad (G_r+\gamma I)\boldsymbol a^*=\boldsymbol f_r.
 \label{eq:gram_system}
\end{equation}
The manufactured problem uses an unregularized dense solve. The Buckley--Leverett problem uses an unregularized least-squares solve of the Gram system. The quarter five-spot problem uses a dense solve with $\gamma=10^{-12}$.

\subsection{Adaptive online solution}
At each flow evaluation, the previously accepted coefficients are tested with the current face resistances and lifting. Define
\begin{equation}
 \boldsymbol r_r=\Psi^\top\left[W(\boldsymbol S)
  (\boldsymbol u_{\mathrm{lift}}+\Psi\boldsymbol a^{\mathrm{old}})+\boldsymbol d\right],
 \qquad
 \eta_r=\frac{\|\boldsymbol r_r\|_2}{\max(\|\boldsymbol f_r\|_2,\varepsilon)}.
 \label{eq:refresh_indicator}
\end{equation}
\begin{rmk}
The unregularized reduced-system residual determines whether the coefficients are refreshed. The positive denominator floor is the smallest normal floating-point number in the manufactured problem and $10^{-30}$ in the other two problems.
\end{rmk}

\begin{proposition}[Residual--flux identity]\label{prop:residual-flux}
Fix the saturation, source, boundary data, and full-column-rank basis $\Psi$, with positive face resistances and $\gamma\geq0$. Let $\boldsymbol a^*$ solve Eq.~\eqref{eq:gram_system}, and define
\begin{equation}
 H_r=G_r+\gamma I,\qquad
 \widehat{\boldsymbol r}_r
 =H_r\boldsymbol a^{\mathrm{old}}-\boldsymbol f_r
 =\boldsymbol r_r+\gamma\boldsymbol a^{\mathrm{old}}.
 \label{eq:regularized_coefficient_residual}
\end{equation}
For $\boldsymbol u_r^*=\boldsymbol u_{\mathrm{lift}}+\Psi\boldsymbol a^*$ and $\boldsymbol u_r^{\mathrm{old}}=\boldsymbol u_{\mathrm{lift}}+\Psi\boldsymbol a^{\mathrm{old}}$, the identity is
\begin{equation}
 \|\boldsymbol u_r^{\mathrm{old}}-\boldsymbol u_r^*\|_W^2
 +\gamma\|\boldsymbol a^{\mathrm{old}}-\boldsymbol a^*\|_2^2
 =\widehat{\boldsymbol r}_r^\top H_r^{-1}\widehat{\boldsymbol r}_r,
 \qquad \|\boldsymbol v\|_W^2=\boldsymbol v^\top W\boldsymbol v.
 \label{eq:residual_flux_identity}
\end{equation}
\end{proposition}
\begin{proof}
Set $\boldsymbol e=\boldsymbol a^{\mathrm{old}}-\boldsymbol a^*$. The positive definite matrix $H_r$ satisfies $H_r\boldsymbol e=\widehat{\boldsymbol r}_r$. Hence
\[
 \widehat{\boldsymbol r}_r^\top H_r^{-1}\widehat{\boldsymbol r}_r
 =\boldsymbol e^\top H_r\boldsymbol e
 =(\Psi\boldsymbol e)^\top W(\Psi\boldsymbol e)+\gamma\boldsymbol e^\top\boldsymbol e,
\]
which gives Eq.~\eqref{eq:residual_flux_identity}.
\end{proof}
For $\gamma=0$, the right-hand side is $\boldsymbol r_r^\top G_r^{-1}\boldsymbol r_r$. It gives the resistance-weighted flux difference between the cached coefficients and the current reduced minimizer. The implemented indicator in Eq.~\eqref{eq:refresh_indicator} evaluates the projected residual using matrix--vector products.

A refresh solves Eq.~\eqref{eq:gram_system} when $\eta_r>\tau_r$ or the consecutive reuse count reaches $N_{\mathrm{reuse}}$. All experiments use $\tau_r=10^{-2}$ and $N_{\mathrm{reuse}}=8$. Initialization also triggers a solve. The manufactured and Buckley--Leverett problems force coefficient refreshes at output diagnostics. The quarter five-spot problem applies the same residual and reuse tests to its output evaluations. Refresh statistics count flow evaluations, including RK stages and output evaluations.

Pressure is reconstructed by minimizing the discrete Darcy mismatch,
\begin{equation}
 \boldsymbol p_r=\mathop{\arg\min}_{\boldsymbol q\in Q_h^0}
 \frac12\|B^\top\boldsymbol q-(W\boldsymbol u_r+\boldsymbol d)\|_2^2,
 \qquad BB^\top\boldsymbol p_r=B(W\boldsymbol u_r+\boldsymbol d).
\end{equation}
For pure Neumann boundaries, $Q_h^0$ imposes zero volume-weighted mean pressure. A fixed incidence-system factorization is reused for projection, lifting, and pressure recovery. Pressure is recovered at every flow evaluation in the manufactured and quarter five-spot problems, and at initialization and output diagnostics in the Buckley--Leverett problem.

The complete online procedure is summarized in Algorithm~\ref{alg:ours}.

\begin{algorithm}[H]
\caption{Ours: conservative random-feature flux reduction within IMPES}
\begin{algorithmic}[1]
\Require FV mesh, initial saturation $\boldsymbol S^0$, fluid and source data, boundary data, final time $T$, random-feature settings, $\tau_r$, $N_{\mathrm{reuse}}$
\State Generate case-specific random-feature candidates, project them onto $\ker(B)$, and construct the compressed conservative basis $\Psi$
\State Construct the source-compatible lifting and initialize the coefficient vector as unavailable
\State Set $t\gets0$ and initialize $\boldsymbol S\gets\boldsymbol S^0$
\While{$t<T$}
    \For{each SSP-RK2 stage}
        \State Evaluate mobilities, $W(\boldsymbol S)$, source data, and boundary data
        \State Update $\boldsymbol u_{\mathrm{lift}}$ when the source varies in time
        \State Evaluate the refresh indicator and the reuse limit
        \If{initialization, scheduled refresh, $\eta_r>\tau_r$, or reuse limit is reached}
            \State Assemble $G_r$ and $\boldsymbol f_r$, solve Eq.~\eqref{eq:gram_system}, and reset the reuse count
        \Else
            \State Reuse the accepted coefficients and increment the reuse count
        \EndIf
        \State Form $\boldsymbol u_r=\boldsymbol u_{\mathrm{lift}}+\Psi\boldsymbol a$
        \State Recover pressure when required for output or diagnostics
        \State Evaluate the shared water-face flux and transport residual
        \If{first RK stage}
            \State Select a stable $\Delta t$ and restrict it to the next output time and $T$
        \EndIf
    \EndFor
    \State Complete the SSP-RK2 saturation update and set $t\gets t+\Delta t$
\EndWhile
\State Return pressure, reduced total flux, and saturation at requested output times
\end{algorithmic}
\label{alg:ours}
\end{algorithm}

At each RK stage, the stage saturation determines the mobilities, face resistances, phase sources, and refresh indicator. A triggered refresh computes new coefficients; a reuse evaluation retains the cached coefficients. The resulting flux gives $u_{w,f}=f_w(S_{w,f}^{\mathrm{up}})u_{r,f}$, with reconstruction specified for each experiment. SSP-RK2 advances the cellwise saturation using these stage water-face fluxes.

\section{Numerical experiments}
We examine a smooth manufactured solution, Buckley--Leverett displacement, and a quarter five-spot well configuration. All three problems use homogeneous scalar permeability. The full-order finite-volume model is denoted by FOM and the proposed method by Ours. Both methods use SSP-RK2 transport updates with CFL number 0.4.

For a reference field $\boldsymbol v^{\mathrm{ref}}$ and weights $w_i>0$, the relative field errors are
\begin{equation}
 E_k(\boldsymbol v)=\left(\frac{\sum_iw_i|v_i-v_i^{\mathrm{ref}}|^k}
 {\sum_iw_i|v_i^{\mathrm{ref}}|^k}\right)^{1/k},\quad k=1,2,
 \qquad
 E_\infty(\boldsymbol v)=\frac{\max_i|v_i-v_i^{\mathrm{ref}}|}{\max_i|v_i^{\mathrm{ref}}|}.
 \label{eq:field_error_norms}
\end{equation}
Cell-field errors use pore-volume weights. The reference fields and face weights are specified with the corresponding experiments.

At each flow evaluation, FOM assembles and solves the mobility-dependent pressure system. Online time includes flux computation, pressure recovery, transport, and output diagnostics. For the quarter five-spot runs, total wall time includes mesh setup, basis construction, and the complete simulation.

Computations use an \texttt{Intel Core i7-9750H} processor at 2.60~GHz with 15.9~GB RAM. The software environment is \texttt{Python} 3.11.14, \texttt{NumPy} 1.26.4, and \texttt{SciPy} 1.17.1, with Intel MKL using six BLAS threads. The FOM pressure systems use \texttt{scipy.sparse.linalg.spsolve}. The fixed incidence systems use a reusable \texttt{splu} factorization, and the reduced systems use the dense solves specified in Section~\ref{sec:random_feature_flux_reduction}.

\subsection{Manufactured solution}
On $(0,1)^2\times[0,0.5]$, consider
\begin{equation}
 S_w^{\mathrm{ex}}=0.5+0.1\sin(\pi x)\sin(\pi y)e^{-t},\qquad
 p^{\mathrm{ex}}=1-x+0.1\sin(\pi x)\sin(\pi y)e^{-t}.
\end{equation}
The permeability is $\boldsymbol K=I$. Pressure takes its prescribed exact value on the entire boundary, and the exact saturation is imposed on inflow faces. Relative permeabilities follow the Corey model,
\begin{equation}
 S_e=\frac{S_w-S_{wc}}{1-S_{wc}-S_{or}},\qquad
 k_{rw}=S_e^{n_w},\qquad k_{ro}=(1-S_e)^{n_o}.
\end{equation}
The physical and temporal parameters are listed in Table~\ref{tab:case1_params}.
\begin{table}[pos=htbp]
\centering
  \caption{Parameter setting of case: manufactured solution.}
  \begin{adjustbox}{max width=\linewidth}
\begin{tabular}{p{4.8cm} p{4.2cm}}
    \toprule
    Parameter & Value \\
    \midrule
    Porosity $\phi$ & $0.2$ \\
    Absolute permeability $\boldsymbol{K}$ & $\boldsymbol{I}$ \\
    Water‑phase viscosity $\mu_w$ & $1$ \\
    Oil‑phase viscosity $\mu_o$ & $5$ \\
    Connate‑water saturation $S_{wc}$ & $0.2$ \\
    Residual‑oil saturation $S_{or}$ & $0.2$ \\
    Corey exponents $n_{w},n_{o}$ & $2,2$ \\
    Final time $T$ & $0.5$ \\
    Computational mesh & $16^2,\,32^2,\,64^2$ \\
    CFL number & $0.4$ \\
    Output time instants & $\{0,0.125,0.25,0.375,0.5\}$ \\
    \bottomrule
  \end{tabular}
\end{adjustbox}
  \label{tab:case1_params}
\end{table}

The forcing is manufactured with the same finite-volume operators used by the solvers. Let $V=\operatorname{diag}(|E|)$ and $A_h(\boldsymbol S)=BT(\boldsymbol S)B^\top$. The source densities are
\begin{equation}
 \boldsymbol q_{t,h}(t)=V^{-1}\left[A_h(\boldsymbol S^{\mathrm{ex}})\boldsymbol p^{\mathrm{ex}}-\boldsymbol b_{D,h}\right],\qquad
 \boldsymbol q_{w,h}(t)=\phi\,\partial_t\boldsymbol S^{\mathrm{ex}}+V^{-1}B\boldsymbol F_{w,h}^{\mathrm{ex}}.
\end{equation}
The manufactured source makes the prescribed fields an exact solution of the semi-discrete equations.

The domain is partitioned into $4\times4$ patches. Each patch contains 24 tanh features and one constant feature, giving 400 pressure candidates. Weights are sampled from $\mathcal N(0,3^2)$ and biases uniformly from $[-2,2]$ using pressure-feature seed 2027. The reference transmissibilities use $S_w^{\mathrm{ex}}(\boldsymbol x,0)$. Conservative projection and SVD retain ranks 248, 400, and 400 on the $16^2$, $32^2$, and $64^2$ meshes. Saturation uses first-order upwind fluxes. A pore-volume-weighted redistribution restores global water inventory after any bound correction.

\begin{figure}[pos=htbp]
 \centering
 \includegraphics[width=\linewidth]{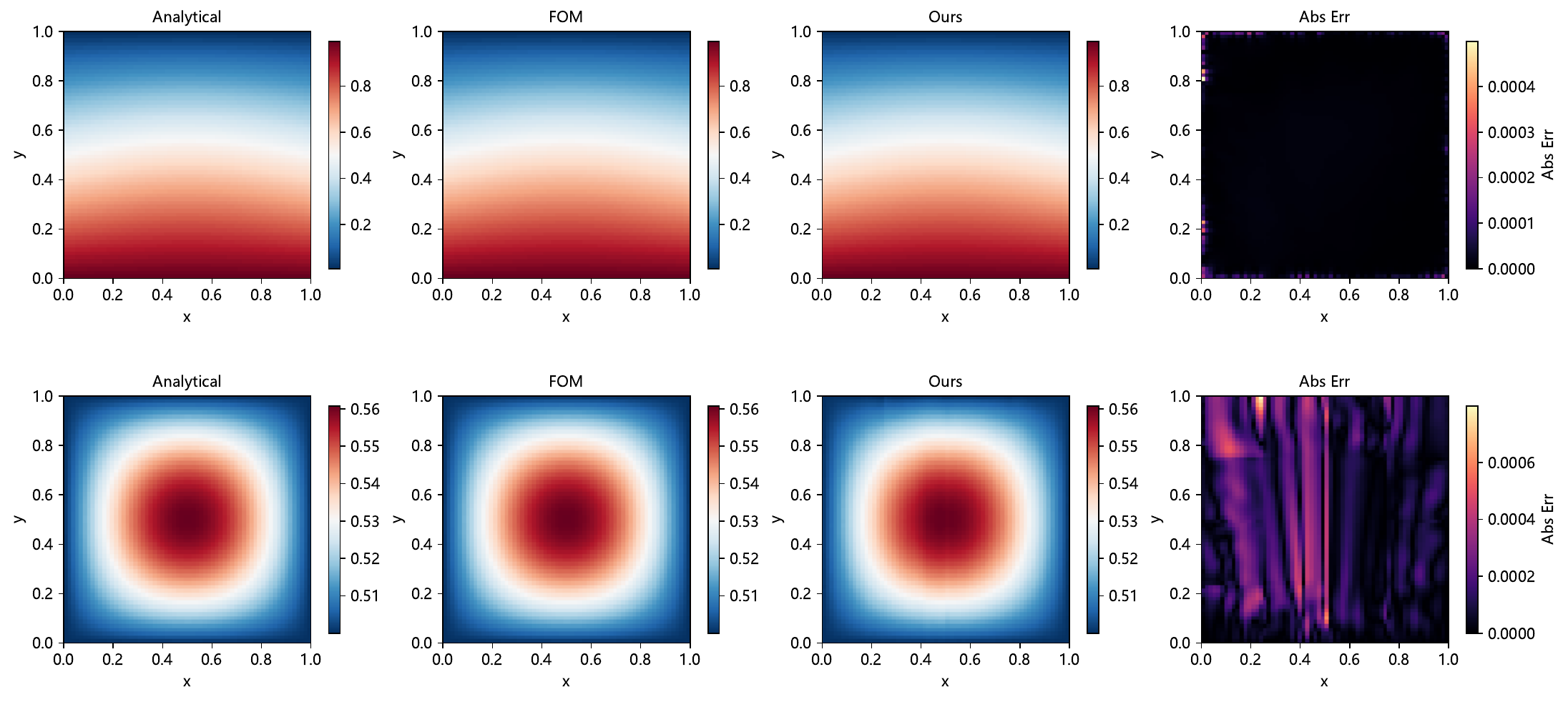}
 \caption{Manufactured solution at $t=0.5$ on the $64^2$ mesh. Top: pressure. Bottom: water saturation. Columns show the exact solution, FOM, Ours, and the absolute error of Ours relative to the exact solution.}
 \label{fig:final_snap_manufactured_solution}
\end{figure}
Figure~\ref{fig:final_snap_manufactured_solution} compares the terminal fields. Ours reproduces the pressure gradient and the smooth saturation maximum. Table~\ref{tab:relative_error} reports errors relative to the exact fields at $t=0.5$. On the finest mesh, the relative $L^2$ errors are $3.9244\times10^{-5}$ for pressure and $3.1602\times10^{-4}$ for saturation. Over the five output times, their maximum values are $5.2752\times10^{-5}$ and $3.5277\times10^{-4}$, respectively. The terminal saturation relative $L^2$ error increases from $1.2567\times10^{-4}$ to $3.1602\times10^{-4}$ across the three meshes.
\begin{table}[pos=htbp]
  \centering
  \caption{Manufactured-solution errors relative to the exact fields at $t=0.5$}
  \begin{adjustbox}{max width=\linewidth}
\begin{tabular}{p{1.0cm} p{2.6cm} p{2.8cm} p{2.8cm} p{2.8cm}}
    \toprule
    Mesh & Variable & Relative $L^1$ & Relative $L^2$ & Relative $L^\infty$ \\
    \midrule
    $16^2$ & Pressure & $2.0461\times10^{-5}$ & $2.2226\times10^{-5}$ & $3.3266\times10^{-5}$ \\
    $16^2$ & Water saturation & $9.0190\times10^{-5}$ & $1.2567\times10^{-4}$ & $4.3398\times10^{-4}$ \\
    \midrule
    $32^2$ & Pressure & $9.3020\times10^{-6}$ & $1.3507\times10^{-5}$ & $8.9893\times10^{-5}$ \\
    $32^2$ & Water saturation & $1.2708\times10^{-4}$ & $1.7153\times10^{-4}$ & $7.9491\times10^{-4}$ \\
    \midrule
    $64^2$ & Pressure & $1.9159\times10^{-5}$ & $3.9244\times10^{-5}$ & $5.0233\times10^{-4}$ \\
    $64^2$ & Water saturation & $2.3586\times10^{-4}$ & $3.1602\times10^{-4}$ & $1.4242\times10^{-3}$ \\
    \bottomrule
  \end{tabular}
\end{adjustbox}
  
  \label{tab:relative_error}
\end{table}

Table~\ref{tab:perf_stats} reports conservation and refresh statistics. The maximum absolute basis-divergence entry is $1.11\times10^{-16}$. The phase and total balance residuals are computed from the fully discrete SSP-RK2 updates and are at most $1.05\times10^{-12}$ over the three meshes. The largest recorded projected indicator is $5.09\times10^{-3}$. Refresh rates range from 11.61\% to 12.57\%.
\begin{table}[pos=htbp]
  \centering
  \caption{Manufactured-solution conservation and refresh statistics. Phase and total residuals are maxima over time-step records; basis divergence is the maximum absolute matrix entry}
  \begin{adjustbox}{max width=\linewidth}
\begin{tabular}{p{1.0cm} p{0.8cm} p{1.8cm} p{2.8cm} p{2.8cm} p{2.8cm} p{2.0cm}}
    \toprule
    Mesh & Rank & $\max|B\Psi|$ & Max water residual & Max oil residual & Max total residual & Refresh rate \\
    \midrule
    $16^2$ & 248 & $1.11\times10^{-16}$ & $1.17\times10^{-14}$ & $2.40\times10^{-14}$ & $2.22\times10^{-14}$ & 12.57\%  \\
    $32^2$ & 400 & $1.11\times10^{-16}$ & $6.33\times10^{-14}$ & $1.02\times10^{-13}$ & $9.73\times10^{-14}$ & 11.85\%  \\
    $64^2$ & 400 & $1.11\times10^{-16}$ & $9.91\times10^{-13}$ & $1.04\times10^{-12}$ & $4.83\times10^{-13}$ & 11.61\%  \\
    \bottomrule
  \end{tabular}
\end{adjustbox}
  \label{tab:perf_stats}
\end{table}

The online costs in Table~\ref{tab:timing} give speedups of 1.33--1.66 over FOM. On the $64^2$ mesh, lifting, indicator evaluation, reduced solves, and pressure recovery take 0.888, 3.848, 3.552, and 0.973 seconds, respectively. The offline construction takes 0.936 seconds on that mesh.
\begin{table}[pos=htbp]
  \centering
  \caption{Manufactured-solution computational costs.}
  \begin{adjustbox}{max width=\linewidth}
\begin{tabular}{p{1.2cm} p{2.8cm} p{2.8cm} p{2.8cm} p{2.8cm}}
    \toprule
    Mesh & Ours offline/s & Ours online/s & FOM online/s & Online speedup \\
    \midrule
    $16^2$ & 0.251 & 2.425 & 3.213 & 1.33 \\
    $32^2$ & 0.280 & 15.361 & 25.451 & 1.66 \\
    $64^2$ & 0.936 & 127.180 & 187.789 & 1.48 \\
    \bottomrule
  \end{tabular}
\end{adjustbox}
  \label{tab:timing}
\end{table}

\subsection{Buckley--Leverett displacement}
The domain is $(0,1)\times(0,0.1)$ with unit permeability and porosity 0.2. The left and right pressures are 1 and 0, and the top and bottom boundaries are impermeable. Initial and injected water saturations are 0.2 and 0.8. The fluid parameters match Table~\ref{tab:case1_params}. Displacement states are compared at the same cumulative pore volume injected,
\begin{equation}
 \mathrm{PVI}(t)=\frac{1}{\phi|\Omega|}\int_0^t Q_{\mathrm{in}}(\tau)\,d\tau.
 \label{eq:pvi}
\end{equation}
The Buckley--Leverett tangency condition gives $S_w^\star=0.444949$. In the coordinates $x/L$ and PVI, the shock speed is 2.874575 and breakthrough occurs at PVI 0.347878.

The meshes are $50\times5$, $100\times10$, and $200\times20$. An $8\times2$ partition carries 24 tanh pressure features per patch. With seed 2026, the weights follow $\mathcal N(0,3^2)$ and the biases are uniform on $[-1,1]$. The final ranks, including the horizontal throughflow mode, are 9, 19, and 39. Both FOM and Ours use TVD--MUSCL reconstruction with a minmod limiter, zero boundary-cell slopes, and shared numerical face fluxes. A reconstructed state outside its local stencil range is replaced by the corresponding cell average.

\begin{figure}[pos=htbp]
 \centering
 \includegraphics[width=\linewidth]{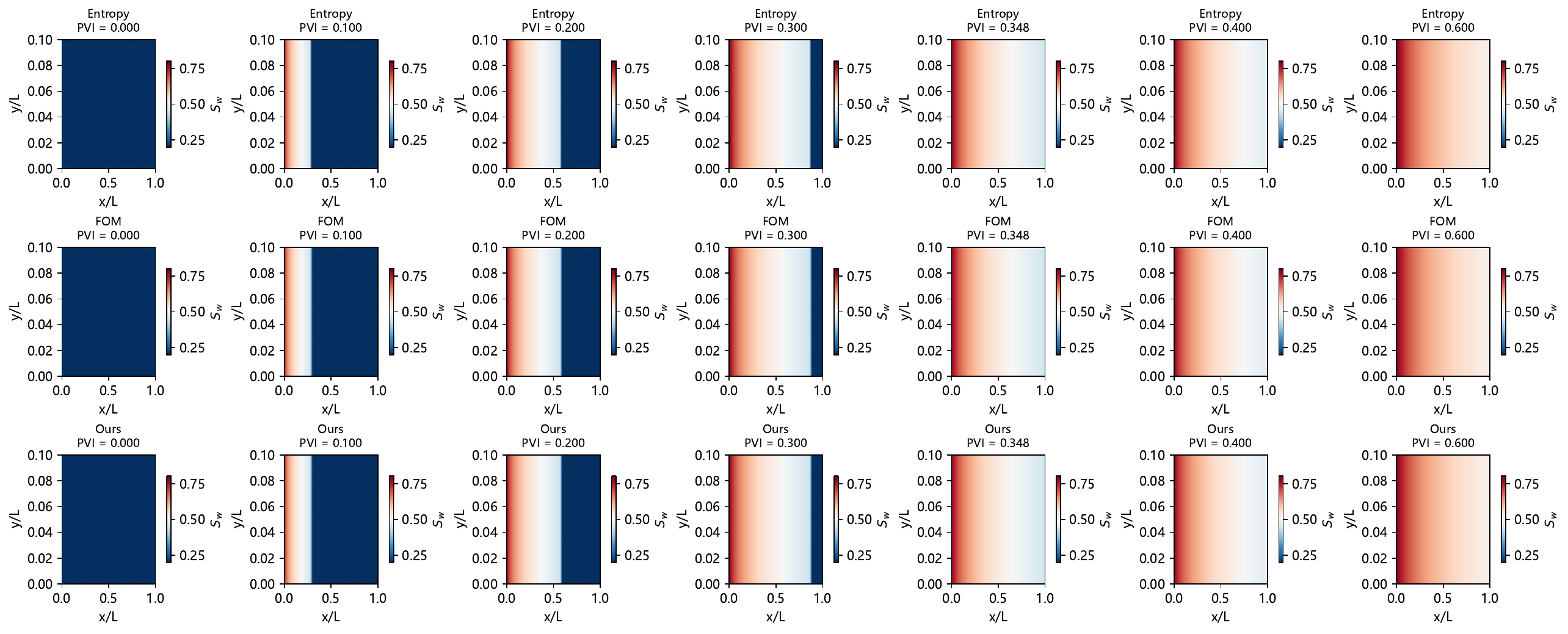}
 \caption{Buckley--Leverett water-saturation fields at selected PVI values: entropy solution, FOM, and Ours.}
 \label{fig:saturation_snap_BL}
\end{figure}
\begin{figure}[pos=htbp]
 \centering
 \includegraphics[width=.8\linewidth]{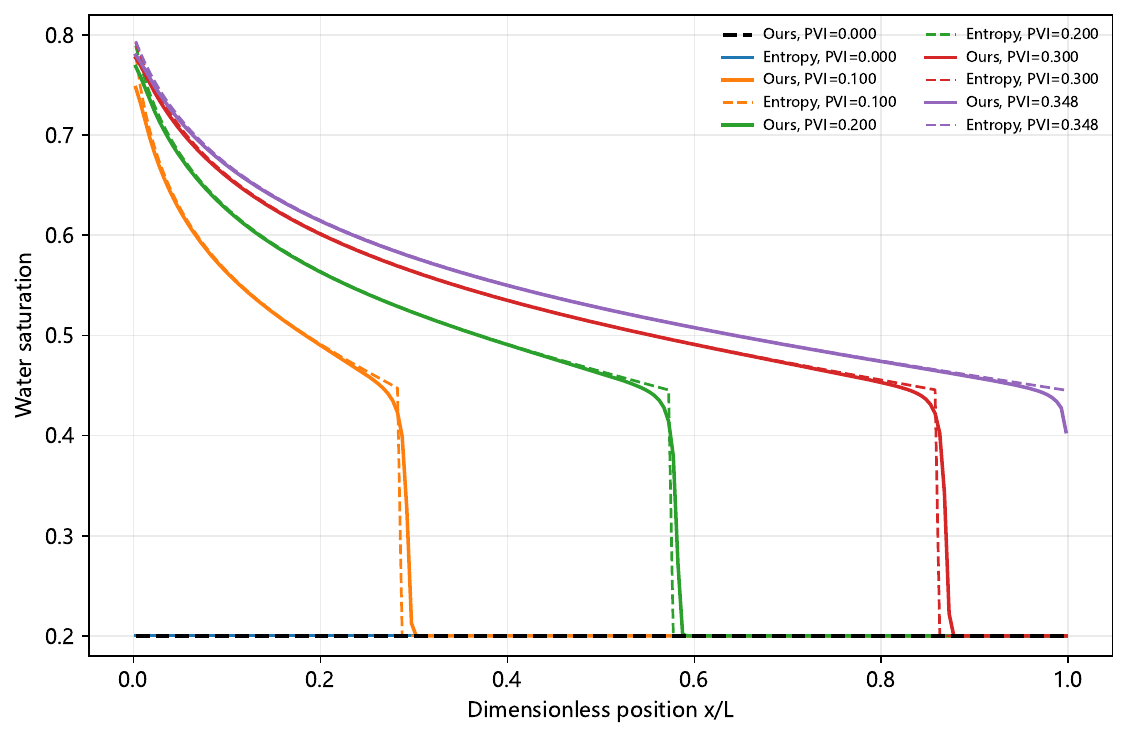}
 \caption{Buckley--Leverett saturation profiles from Ours and the entropy solution near and before theoretical breakthrough.}
 \label{fig:saturation_breakthrough_BL}
\end{figure}
The fields in Figure~\ref{fig:saturation_snap_BL} retain the one-dimensional displacement structure. Figure~\ref{fig:saturation_breakthrough_BL} resolves the rarefaction and advancing shock. At PVI 0.3, the Ours--FOM relative $L^1$ errors are approximately $2\times10^{-5}$ (Table~\ref{tab:bl_accuracy}). For entropy comparisons, the reference norm uses the mobile saturation $S_w^{\mathrm{entropy}}-S_{wc}$. The shock location is the linearly interpolated 50\% crossing of the jump $S_w^\star-S_{wc}$ in the transversely averaged profile. Transition width is the distance between the 10\% and 90\% crossings, divided by $\Delta x$. The relative $L^1$ error decreases from $3.13\times10^{-2}$ to $1.03\times10^{-2}$ as the mesh is refined. The front-position error decreases from $1.80\times10^{-2}$ to $5.96\times10^{-3}$. The transition widths are 2.880, 2.928, and 2.896 cells on the three meshes.
\begin{table}[pos=htbp]
  \centering
  \caption{Accuracy, shock-resolution, and breakthrough diagnostics
  for the Buckley--Leverett problem.}
  \label{tab:bl_accuracy}
  \renewcommand{\arraystretch}{1.15}
  \setlength{\tabcolsep}{4pt}
  \begin{adjustbox}{max width=\linewidth}
    \begin{tabular}{lccccc}
      \toprule
      Grid
      & \makecell{Ours--FOM\\relative $L^1$ error}
      & \makecell{Ours--entropy\\relative $L^1$ error}
      & \makecell{Shock-position\\error}
      & \makecell{Transition width\\in cells}
      & \makecell{Relative breakthrough\\PVI error} \\
      \midrule
      $50\times 5$
      & $1.64\times10^{-5}$
      & $3.13\times10^{-2}$
      & $1.80\times10^{-2}$
      & $2.880$
      & $4.580\%$ \\
      
      $100\times 10$
      & $2.26\times10^{-5}$
      & $1.78\times10^{-2}$
      & $1.03\times10^{-2}$
      & $2.928$
      & $2.432\%$ \\
      
      $200\times 20$
      & $2.03\times10^{-5}$
      & $1.03\times10^{-2}$
      & $5.96\times10^{-3}$
      & $2.896$
      & $1.255\%$ \\
      \bottomrule
    \end{tabular}
  \end{adjustbox}
\end{table}

On the $200\times20$ grid, MUSCL reduces the saturation $L^1$ error by 60.16\%, the shock-position error by 64.88\%, and the transition width by 53.08\% relative to first-order upwinding. Numerical breakthrough uses a producer water-cut threshold of 0.01 and linear interpolation between successive time-step records.

Table~\ref{tab:bl_conservation_timing} summarizes the fully discrete phase balances, saturation bounds, and cost. Phase residuals are at most $1.20\times10^{-12}$, and saturation remains in $[0.2,0.8]$. The online speedup increases from 1.92 to 2.47 with refinement. Coefficients are refreshed at approximately 11--12\% of the recorded flow evaluations.
\begin{table}[pos=htbp]
  \centering
  \caption{Conservation, saturation bounds, adaptive refresh, and computational
  cost for the Buckley--Leverett problem.}
  \label{tab:bl_conservation_timing}
  \renewcommand{\arraystretch}{1.15}
  \setlength{\tabcolsep}{3.5pt}
  \begin{adjustbox}{max width=\linewidth}
    \begin{tabular}{lcccccccc}
      \toprule
      Grid
      & \makecell{Max total\\residual}
      & \makecell{Max phase\\residual}
      & \makecell{Saturation\\range}
      & \makecell{Refresh\\rate}
      & \makecell{Offline\\time (s)}
      & \makecell{Online\\time (s)}
      & \makecell{FOM online\\time (s)}
      & \makecell{Online\\speedup} \\
      \midrule
      $50\times 5$
      & $1.10\times10^{-14}$
      & $1.04\times10^{-12}$
      & $[0.200,\,0.787]$
      & $11.88\%$
      & $0.581$
      & $8.253$
      & $15.858$
      & $1.92$ \\
      
      $100\times 10$
      & $3.40\times10^{-14}$
      & $2.49\times10^{-13}$
      & $[0.200,\,0.793]$
      & $11.30\%$
      & $1.096$
      & $47.655$
      & $114.504$
      & $2.40$ \\
      
      $200\times 20$
      & $1.04\times10^{-13}$
      & $1.20\times10^{-12}$
      & $[0.200,\,0.796]$
      & $11.21\%$
      & $3.149$
      & $363.441$
      & $897.033$
      & $2.47$ \\
      \bottomrule
    \end{tabular}
  \end{adjustbox}
\end{table}

\subsection{Quarter five-spot problem}
\begin{figure}[pos=htbp]
 \centering
 \includegraphics[width=.45\linewidth]{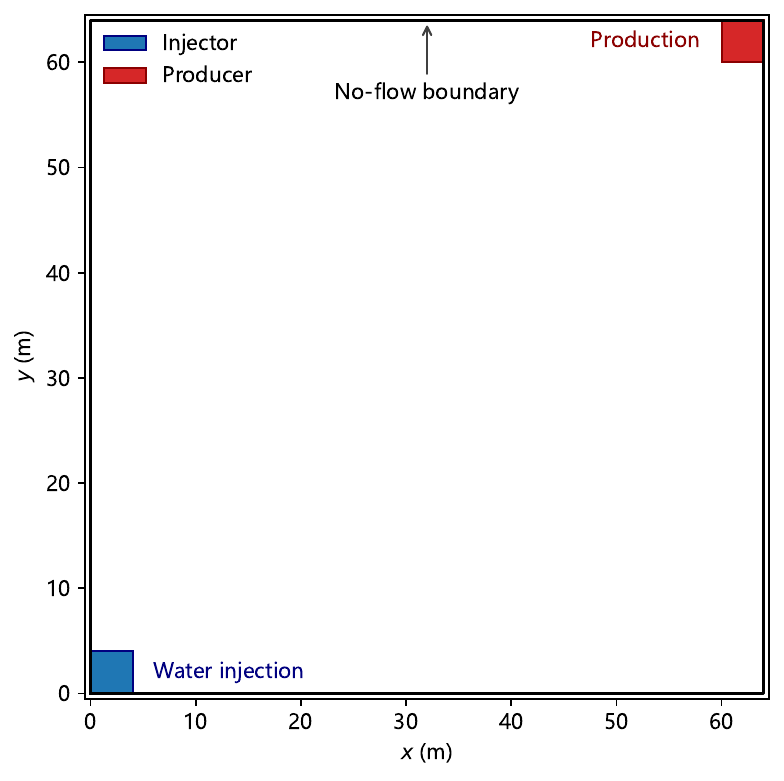}
 \caption{Domain and well regions for the homogeneous quarter five-spot problem. The outer boundary is impermeable.}
 \label{fig:qfs_wells}
\end{figure}

The quarter five-spot domain is $[0,64]\times[0,64]\ \mathrm m^2$. Injection and production occupy $4\,\mathrm m\times4\,\mathrm m$ regions at the lower-left and upper-right corners (Figure~\ref{fig:qfs_wells}). All outer boundaries are impermeable. Porosity is 0.2, and balanced well rates inject 0.2 pore volumes per year. The permeability and viscosity coefficients are $K=1$, $\mu_w=1$, and $\mu_o=5$ in the numerical scaling. The initial saturation is $S_{wc}=0.2$, injection saturation is 0.8, and both Corey exponents are 2.

Let $Q=0.2\phi|\Omega|$ per year and let $|\Omega_I|$ and $|\Omega_P|$ be the well-region areas. The source density is $Q/|\Omega_I|$ in the injector and $-Q/|\Omega_P|$ in the producer. Injection is entirely water; production is split using the local fractional flow. Source densities are multiplied by cell volumes in the discrete balance.

An $8\times8$ patch layout with six features per patch produces 384 candidates from Eq.~\eqref{eq:face_candidates}. The weights follow $\mathcal N(0,3^2)$, biases are uniform on $[-\pi,\pi]$, and the retained rank is 256 on both meshes. The simulations use $64^2$ and $128^2$ grids and end at PVI 1. The saved PVI values are $0$, $0.05$, $0.1$, $0.14246575$, $0.2$, $0.4$, $0.6$, $0.8$, and $1$; the additional value corresponds to 260 days. Field figures and primary tables use seed 2026. Seeds 2027 and 2028 provide additional realizations of the random-feature space.

For the quarter five-spot problem, errors are evaluated against the same-grid FOM at the saved PVI values. Pressure errors use fields with their pore-volume-weighted means subtracted. Flux errors in Eq.~\eqref{eq:field_error_norms} use $w_f=T_f^{\mathrm{geom}}$.

Let $Q_{w,\mathrm{prod}}$ and $Q_{o,\mathrm{prod}}$ denote positive produced phase rates. The production quantities are
\begin{equation}
 \begin{aligned}
 f_{w,\mathrm{prod}}(t)&=\frac{Q_{w,\mathrm{prod}}(t)}{Q_{w,\mathrm{prod}}(t)+Q_{o,\mathrm{prod}}(t)},\\
 R_o(t)&=\frac{\int_0^tQ_{o,\mathrm{prod}}(\tau)\,d\tau}{\sum_E\phi_E|E|(1-S_{wc})},\\
 A_{\mathrm{sweep}}(t)&=\frac{\sum_E\phi_E|E|\,\mathbf 1_{\{S_{w,E}(t)\geq0.3\}}}{\sum_E\phi_E|E|}.
 \end{aligned}
 \label{eq:production_diagnostics}
\end{equation}
The phase production integrals use the SSP-RK2 stage rates. Breakthrough PVI is the first 1\% water-cut crossing, located by linear interpolation between saved production records.

Transport uses first-order upwind face states and SSP-RK2. The reconstruction slopes are zero in this calculation. The time step includes advective and well-source bounds and one-half of the estimated time to a saturation endpoint. When a cell is within $10^{-10}$ of an endpoint, an outward-pointing transport right-hand side is set to zero. Both RK stages are checked against $[S_{wc},1-S_{or}]$ with tolerance $10^{-8}$.

\begin{figure}[pos=htbp]
 \centering
 \includegraphics[width=\linewidth]{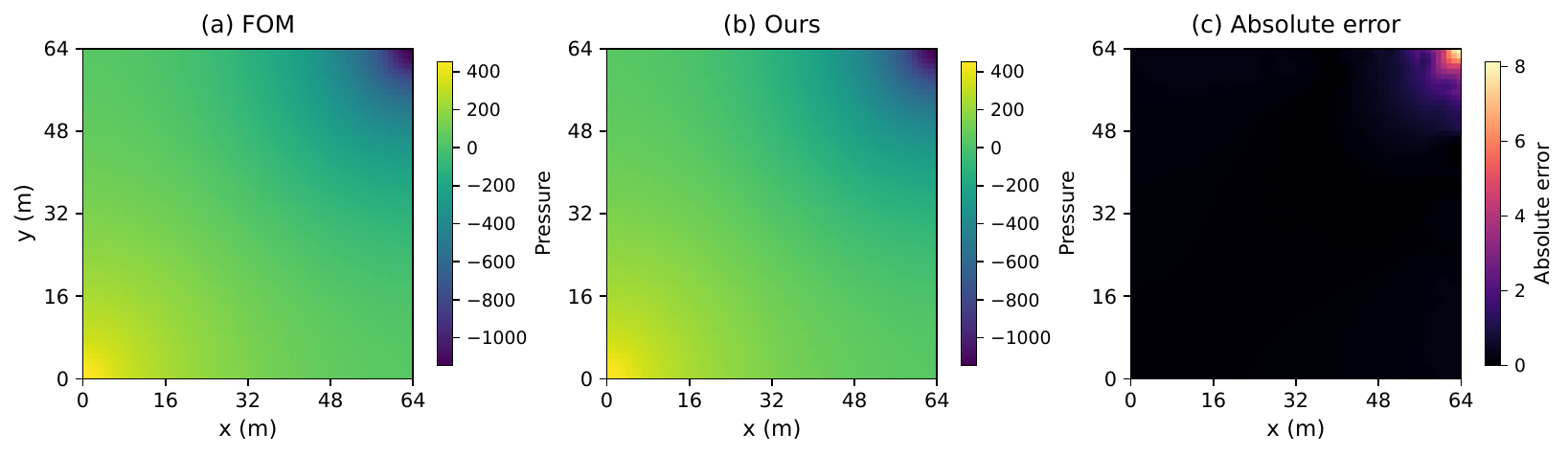}
 \caption{Zero-mean pressure fields from FOM and Ours at PVI 0.4, and their absolute difference, on the $64^2$ quarter five-spot grid. The pressure panels share the same color limits.}
 \label{fig:qfs_pressure_comparison}
\end{figure}
Figure~\ref{fig:qfs_pressure_comparison} compares the pressure fields at PVI 0.4. The relative $L^2$ error is $2.736\times10^{-3}$, and the maximum absolute pressure difference is 8.132 in the numerical pressure units.

\begin{figure}[pos=htbp]
 \centering
 \includegraphics[width=\linewidth]{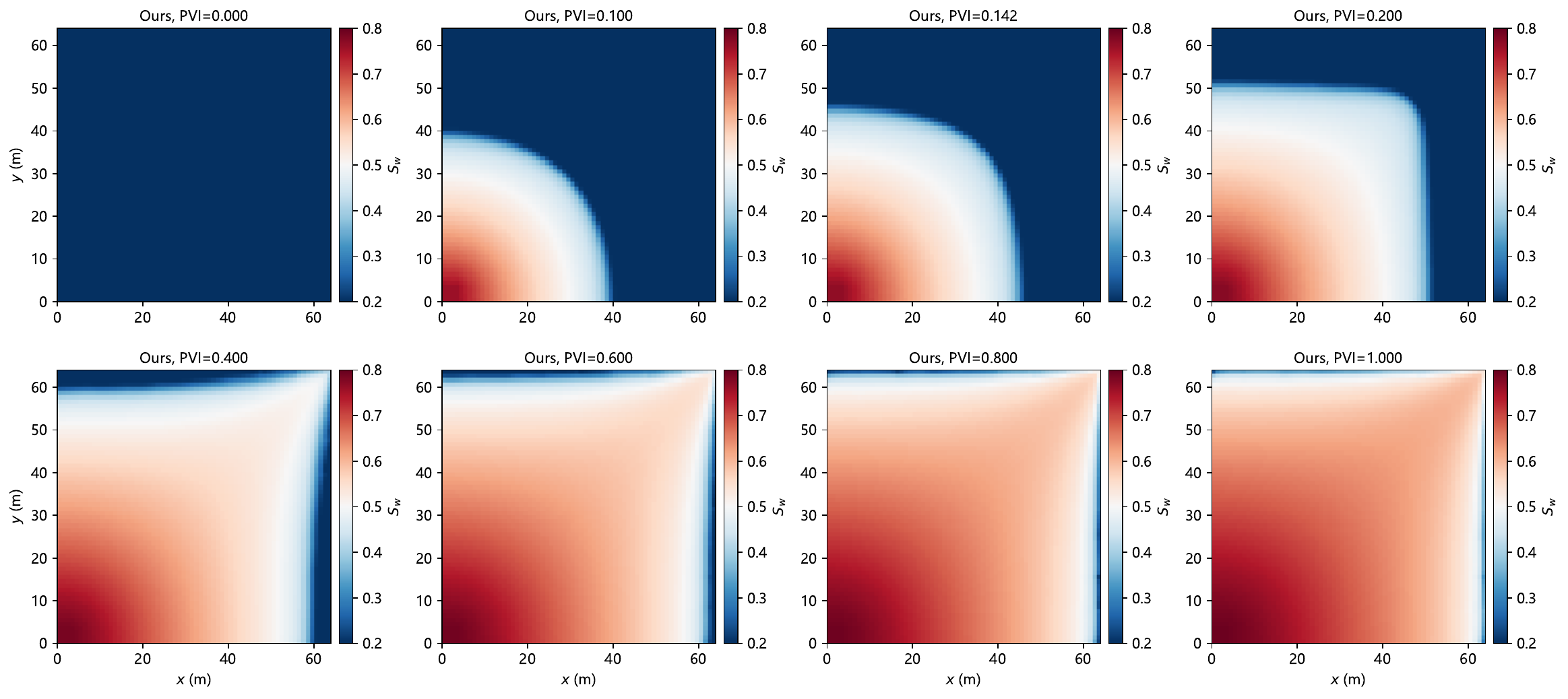}
 \caption{Water-saturation evolution predicted by Ours on the $64^2$ grid for the homogeneous quarter five-spot problem.}
 \label{fig:qfs_ours_saturation_snapshots}
\end{figure}
\begin{figure}[pos=htbp]
 \centering
 \includegraphics[width=\linewidth]{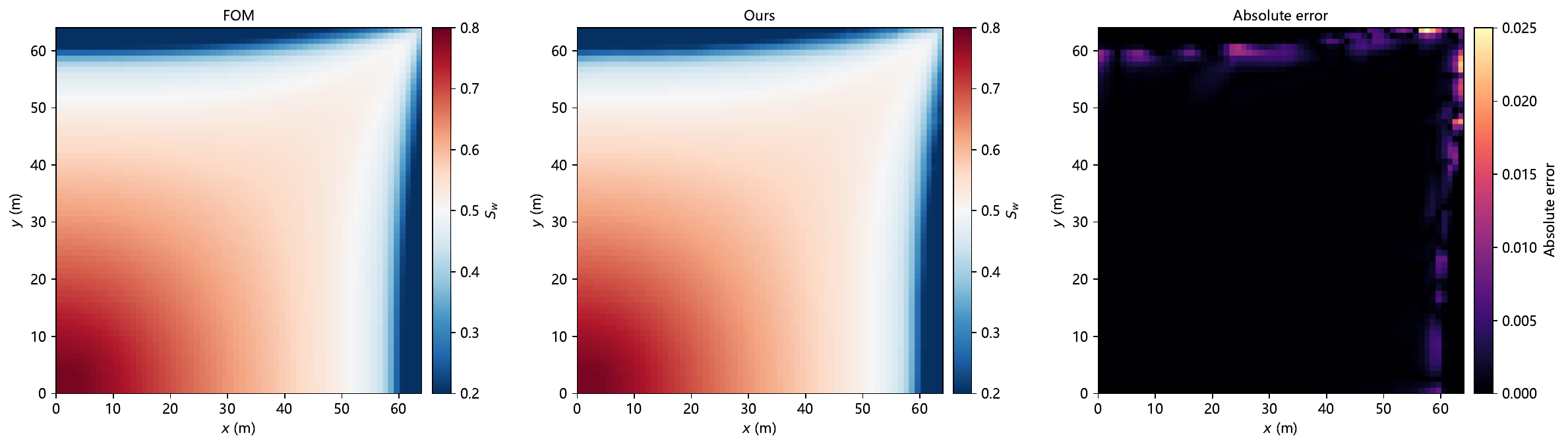}
 \caption{Quarter five-spot saturation at PVI 0.4: FOM, Ours, and their absolute difference on the $64^2$ grid.}
 \label{fig:qfs_saturation_fom_ours_error_pvi_0_4}
\end{figure}
The injected water spreads from the injector and advances towards the production region while preserving diagonal symmetry (Figure~\ref{fig:qfs_ours_saturation_snapshots}). At PVI 0.4, the saturation relative $L^1$ and $L^2$ errors are $9.95\times10^{-4}$ and $3.21\times10^{-3}$, respectively (Figure~\ref{fig:qfs_saturation_fom_ours_error_pvi_0_4}). The maximum absolute error is $2.50\times10^{-2}$. The largest differences occur near the displacement front.

\begin{figure}[pos=htbp]
 \centering
 \includegraphics[width=\linewidth]{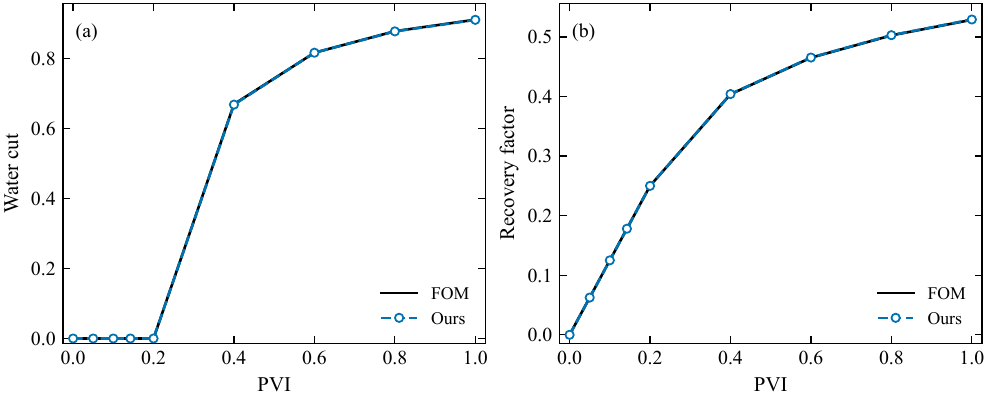}
 \caption{Production responses for the homogeneous quarter five-spot problem on the $64^2$ grid: (a) water cut and (b) recovery factor. Solid black lines show FOM; dashed blue lines with open circles show Ours. Markers identify saved outputs, connected by straight segments.}
 \label{fig:qfs_production_response}
\end{figure}

Figure~\ref{fig:qfs_production_response} compares water cut and oil recovery over the displacement interval.

Table~\ref{tab:qfs_accuracy_production} reports the maximum errors. The pressure relative $L^2$ errors are 0.274\% and 0.394\%, and the saturation relative $L^1$ errors are 0.119\% and 0.156\%. The corresponding flux relative $L^2$ errors are 6.88\% and 8.17\%, evaluated with $T_f^{\mathrm{geom}}$ as face weights. The maximum absolute water-cut errors are $1.25\times10^{-3}$ and $1.51\times10^{-3}$ on the two grids. The recovery errors are $4.42\times10^{-4}$ and $6.08\times10^{-4}$, and the sweep errors are $1.22\times10^{-3}$ and $1.46\times10^{-3}$. The interpolated breakthrough PVI differs from FOM by $2.76\times10^{-5}$ and $3.37\times10^{-5}$ in relative terms.
\begin{table}[pos=htbp]
\centering
\caption{Maximum field and production-response errors of Ours relative to FOM over the saved PVI outputs.}
\label{tab:qfs_accuracy_production}
\setlength{\tabcolsep}{3pt}

\begin{adjustbox}{max width=\linewidth}
\begin{tabular}{c c c c c c c c}
\toprule
Grid & \makecell{Max. pressure\\rel. $L^2$ error} & \makecell{Max. flux\\rel. $L^2$ error} & \makecell{Max. $S_w$\\rel. $L^1$ error} & \makecell{Max. water-cut\\abs. error} & \makecell{Max. recovery\\abs. error} & \makecell{Max. sweep\\abs. error} & \makecell{Breakthrough\\rel. error} \\
\midrule
$64\times64$ & $2.74\times10^{-3}$ & $6.88\times10^{-2}$ & $1.19\times10^{-3}$ & $1.25\times10^{-3}$ & $4.42\times10^{-4}$ & $1.22\times10^{-3}$ & $2.76\times10^{-5}$ \\
$128\times128$ & $3.94\times10^{-3}$ & $8.17\times10^{-2}$ & $1.56\times10^{-3}$ & $1.51\times10^{-3}$ & $6.08\times10^{-4}$ & $1.46\times10^{-3}$ & $3.37\times10^{-5}$ \\
\bottomrule
\end{tabular}
\end{adjustbox}
\end{table}

\begin{figure}[pos=htbp]
 \centering
 \includegraphics[width=\linewidth]{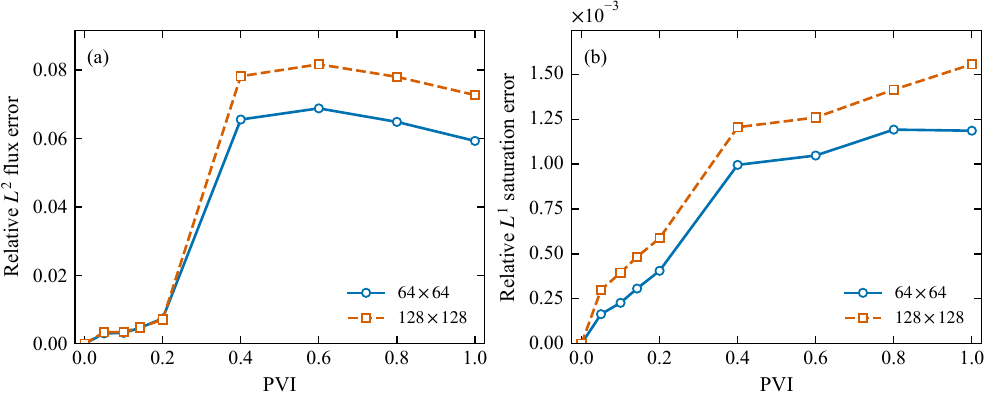}
 \caption{Errors relative to FOM for the homogeneous quarter five-spot problem: (a) total-flux relative $L^2$ error and (b) saturation relative $L^1$ error. Symbols identify saved outputs for seed 2026.}
 \label{fig:qfs_error_evolution}
\end{figure}
Figure~\ref{fig:qfs_error_evolution} relates the field errors to displacement progress. Flux errors increase after PVI 0.2, reaching maximum values of 6.88\% and 8.17\% on the two grids.

The total-flux residual is normalized as $\|B\boldsymbol u-\boldsymbol b\|_\infty/\|\boldsymbol b\|_\infty$. Its maximum values are $2.13\times10^{-12}$ and $1.58\times10^{-11}$ (Table~\ref{tab:qfs_conservation_cost}). Pressure-gauge errors are approximately $3.55\times10^{-14}$. The water-inventory closure,
\begin{equation}
 \left|\sum_E\phi_E|E|(S_{w,E}(t)-S_{wc})
 +\int_0^t Q_{w,\mathrm{prod}}(\tau)\,d\tau-Qt\right|,
\end{equation}
is at most $2.05\times10^{-12}$ and $4.21\times10^{-12}$ on the two grids for seed 2026.
\begin{table}[pos=htbp]
\centering
\caption{Quarter five-spot physical diagnostics at saved outputs and full wall times. Total-flux residuals are normalized by the maximum absolute cell source.}
\label{tab:qfs_conservation_cost}
\setlength{\tabcolsep}{3pt}
\begin{adjustbox}{max width=\linewidth}
\begin{tabular}{c c c c c c c c}
\toprule
Grid & \makecell{Max. total-flux\\residual} & \makecell{Max. pressure-gauge\\error} & $S_w$ range & \makecell{Refresh\\rate} & \makecell{Ours wall\\time (s)} & \makecell{FOM wall\\time (s)} & Speedup \\
\midrule
$64\times64$ & $2.13\times10^{-12}$ & $3.55\times10^{-14}$ & $[0.200,0.794]$ & $21.94\%$ & $168.605$ & $954.775$ & $5.66$ \\
$128\times128$ & $1.58\times10^{-11}$ & $3.55\times10^{-14}$ & $[0.200,0.794]$ & $15.67\%$ & $1079.394$ & $19817.420$ & $18.36$ \\
\bottomrule
\end{tabular}
\end{adjustbox}
\end{table}

\subsection{Refresh activity and random-feature realizations}
Table~\ref{tab:qfs_refresh} summarizes the quarter five-spot refresh activity. The adaptive method performs 1245 reduced solves in 5675 flow evaluations on the $64^2$ mesh. The $128^2$ calculation performs 1493 solves in 9525 evaluations. Their refresh rates are 21.94\% and 15.67\%.
\begin{table}[pos=htbp]
 \centering
 \caption{Adaptive refresh activity for the quarter five-spot problem, seed 2026. Threshold-triggered solves satisfy $\eta_r>10^{-2}$; the other solves arise from initialization or the reuse cap.}
 \label{tab:qfs_refresh}
 \begin{tabular}{lrrrr}
 \toprule Grid & Flow evaluations & Reduced solves & Threshold-triggered & Other solves\\
 \midrule $64^2$ & 5675 & 1245 & 815 & 430\\
 $128^2$ & 9525 & 1493 & 742 & 751\\
 \bottomrule
 \end{tabular}
\end{table}

Table~\ref{tab:qfs_ablation} separates the measured costs of FOM, always-refresh reduction, and adaptive reduction on the $64^2$ grid. Always-refresh reduction gives a factor of 2.25 relative to FOM, and adaptive reuse gives a further factor of 2.52. The maximum saturation errors are $1.188\times10^{-3}$ and $1.192\times10^{-3}$ for the two reduced runs.
\begin{table}[pos=htbp]
 \centering
 \caption{Quarter five-spot refresh comparison on the $64^2$ grid, seed 2026. Errors are maxima over saved outputs.}
 \label{tab:qfs_ablation}
 \begin{tabular}{lrrr}
 \toprule Method & Reduced solves & Max. $E_1(S_w)$ & Total wall time (s)\\
 \midrule FOM & --- & --- & 954.775\\
 Ours, always refresh & 5675 & $1.188\times10^{-3}$ & 424.884\\
 Ours, adaptive refresh & 1245 & $1.192\times10^{-3}$ & 168.605\\
 \bottomrule
 \end{tabular}
\end{table}

Additional random-feature realizations use seeds 2027 and 2028 with the same candidate budget and rank. Table~\ref{tab:qfs_seeds} gives the ranges across the three seeds of each run's maximum field error and wall time. Across both meshes, the largest saturation relative $L^1$ error is $1.56\times10^{-3}$. For seeds 2026--2028, speedups range from 5.66 to 5.84 on the $64^2$ grid and from 18.36 to 21.20 on the $128^2$ grid.
\begin{table}[pos=htbp]
 \centering
 \caption{Ranges across random seeds 2026, 2027, and 2028 for adaptive quarter five-spot simulations. Each error is first maximized over saved outputs.}
 \label{tab:qfs_seeds}
 \begin{adjustbox}{max width=\linewidth}
\begin{tabular}{lcccc}
 \toprule Grid & Max. $E_2(p)$ & Max. $E_2(u)$ & Max. $E_1(S_w)$ & Wall time (s)\\
 \midrule
 $64^2$ & $[1.874,2.736]\times10^{-3}$ & $[3.616,6.881]\times10^{-2}$ & $[0.969,1.192]\times10^{-3}$ & $[163.398,168.605]$\\
 $128^2$ & $[2.663,3.937]\times10^{-3}$ & $[4.811,8.169]\times10^{-2}$ & $[1.324,1.555]\times10^{-3}$ & $[934.610,1079.394]$\\
 \bottomrule
 \end{tabular}
\end{adjustbox}
\end{table}

\FloatBarrier
\section{Discussion}\label{sec:discussion}
The offline construction sets the flux space, and online coefficient updates follow the evolving mobility field. Patchwise masks locate the raw random features, and projection and SVD combine them into global divergence-free flux directions. The source-compatible lifting carries the prescribed cell sources. Coefficient refresh and reuse change the flux distribution through the conservative correction space, with $B\boldsymbol u_r=\boldsymbol b$ maintained by the affine representation.

The online work depends on the number of faces $N_f$, the retained rank $r$, and the refresh frequency. Forming the flux and evaluating the projected residual require $O(N_fr)$ operations. A refresh additionally assembles the Gram matrix in $O(N_fr^2)$ operations and solves its dense system in $O(r^3)$ operations. Pressure recovery applies the precomputed factorization of the fixed incidence system. The saturation-dependent resistance changes at each flow evaluation; the incidence matrix and its factorization remain fixed.

The quarter five-spot comparison separates the measured contributions of flow reduction and coefficient reuse. On the $64^2$ grid, always-refresh reduction takes 424.884~s, compared with 954.775~s for FOM. Adaptive reuse reduces this time to 168.605~s by reducing the number of Gram-system solves from 5675 to 1245. Of these refreshes, 815 are triggered by the residual threshold and 430 by initialization or the reuse limit. On the $128^2$ grid, 742 of the 1493 refreshes are threshold-triggered. These counts describe how the two update controls contribute during the simulations.

\section{Conclusion}\label{sec:conclusion}
We have developed a conservative piecewise random-feature flux-reduction method for finite-volume IMPES simulations of two-phase flow. A lifting and a compressed divergence-free basis define the affine flux space. A saturation-dependent variational problem determines its coefficients, and a projected residual triggers coefficient refresh and reuse. The residual--flux identity expresses the change from cached coefficients to the current reduced minimizer in the resistance-weighted norm.

The manufactured solution tests the implementation with time-dependent forcing, and Buckley--Leverett displacement tests the coupled front transport. In the quarter five-spot problem, the maximum saturation relative $L^1$ errors are $1.19\times10^{-3}$ and $1.56\times10^{-3}$ on the two grids. Complete wall-time speedups are 5.66 and 18.36. The $64^2$ refresh comparison attributes factors of 2.25 and 2.52 to always-refresh flow reduction and subsequent coefficient reuse, respectively.

Future work will investigate fully implicit formulations that jointly solve for the reduced flux coefficients and saturation. We will also explore the method for more complex flow models, such as incorporating gravity and capillary pressure.

\section*{Acknowledgement}
The research of Peiqi Li was funded by the Postgraduate Research Scholarship of Xi'an Jiaotong-Liverpool University (FOSA2412003).

\printcredits

\section*{Declaration of Competing Interests}
The authors declare no competing interests.

\bibliographystyle{cas-model2-names}
\bibliography{cas-refs}



\end{document}